\documentclass[acmsmall,nonacm]{acmart}
\usepackage{amsmath,booktabs,tikz}
\usetikzlibrary{arrows.meta,positioning,shadows}
\definecolor{figink}{HTML}{25333D}
\definecolor{figblue}{HTML}{526C7A}
\definecolor{figwarm}{HTML}{8D6B43}
\definecolor{figpale}{HTML}{E5EEF0}
\setcopyright{none}
\acmConference[Preprint]{Preprint}{}{}
\acmDOI{}
\acmISBN{}
\acmYear{}
\copyrightyear{}
\acmVolume{}
\acmNumber{}
\acmArticle{}
\acmMonth{0}
\newtheorem{theorem}{Theorem}[section]
\newtheorem{lemma}[theorem]{Lemma}
\newtheorem{corollary}[theorem]{Corollary}
\newtheorem{proposition}[theorem]{Proposition}
\newcommand{\Res}{\operatorname{Res}_{\mathrm{set}}}
\newcommand{\rhoL}[1]{\rho_{#1}}
\newcommand{\one}[1]{\mathbf{1}[#1]}
\newcommand{\MC}{\operatorname{MaxCut}}
\newcommand{\Pred}{\operatorname{Pred}}
\newcommand{\Acc}{\operatorname{Acc}}
\newcommand{\eps}{\varepsilon}
\title[Classifying Resilience for a Family of RPQs]{A Structural Classification of Resilience for \texorpdfstring{$aRc\mid ba$}{aRc | ba}}
\author{Jingchuan Ma}
\affiliation{\institution{Fuzhou University Zhicheng College}\city{Fuzhou}\country{China}}
\email{kiciot@qq.com}
\author{Yuqing Shao}
\affiliation{\institution{Fuzhou University Zhicheng College}\city{Fuzhou}\country{China}}
\email{2802503128@qq.com}
\author{Yanhua Liu}
\affiliation{\institution{Fuzhou University}\city{Fuzhou}\country{China}}
\email{Lyhwa@fzu.edu.cn}
\begin{document}
\begin{abstract}
The resilience of a Boolean query is the minimum number of facts whose
deletion makes it false. We classify set resilience for the regular path
queries $aRc\mid ba$, where $a,b,c$ are distinct, $R\subseteq B^*$ is
fixed, $b\in B$, and $a,c\notin B$. Existing results for local and
one-dangling languages do not resolve the case in which the $ba$ branch
reuses both letters. Writing $D=B\setminus\{b\}$, we show that resilience
is in PTIME exactly when $R$ is local and either $R\subseteq D^*$ or
$R\subseteq D^*b$; otherwise its decision problem is NP-complete. In
particular, $ab^*c\mid ba$, identified as unclassified in earlier work,
is NP-complete under set semantics. For local interiors, a minimum-cut
construction accounts for each shared fact once, and three reductions and
path replacements establish the complementary hardness cases. Published
four-legged hardness handles nonlocal interiors. For tractable cases an
explicit DFA and nonnegative rational deletion costs admit a uniform
polynomial-time algorithm; the same boundary holds for bag resilience with
binary-encoded multiplicities.
\end{abstract}
\maketitle
\hypersetup{pdfauthor={Jingchuan Ma, Yuqing Shao, Yanhua Liu}}
\thispagestyle{plain}
\pagestyle{plain}
\noindent\textbf{Email addresses:} \href{mailto:kiciot@qq.com}{kiciot@qq.com}; \href{mailto:2802503128@qq.com}{2802503128@qq.com}; \href{mailto:Lyhwa@fzu.edu.cn}{Lyhwa@fzu.edu.cn}.
\par\smallskip

\section{Introduction}
Resilience measures the robustness of a Boolean query answer: it is the
minimum number of input facts that must be deleted to make the answer
false~\cite{freire}. This source-side deletion problem is related to view
updates~\cite{BunemanKT02}, reverse data management~\cite{MeliouGS11},
and tuple responsibility~\cite{MeliouGMS10}. For graph databases, a
Boolean regular path query (RPQ) asks whether a directed walk has a label
in a given regular language~\cite{angles2017foundations}. Resilience asks
for a minimum-cost way to eliminate all such walks.

Amarilli et al.~\cite{rpq2025,rpq} show that resilience is tractable for local
languages, specified by permitted first and last letters and adjacent pairs,
and also for one-dangling languages, obtained by adding a two-letter word
with a fresh letter to a local language. Their four-legged criterion gives
hardness for many nonlocal languages, but these results do not classify all
RPQs. In particular, the extended version identifies $ab^*c\mid ba$ as
unclassified~\cite{rpq}. Separately, a decidable dichotomy for two-way RPQs
under bag semantics follows from valued constraint satisfaction~\cite{vcsp};
its hardness conclusions do not automatically apply to set databases.

We study the family $aRc\mid ba$, where $a,b,c$ are distinct,
$R\subseteq B^*$ is regular, $b\in B$, and $a,c\notin B$. We call $R$ the
interior language. The branches share $a$, and may also share $b$. A single
$b$ fact can take part in both an $aRc$ witness and a $ba$ witness; deleting
it breaks both at one cost.
This interaction is absent from the fresh-letter case of the one-dangling
theorem. It also prevents a direct application of a product-network cut
that charges each use of a fact independently.

Our classification is stated for each fixed $R$ in data complexity. Put
$D=B\setminus\{b\}$. Set resilience is in PTIME when $R$ is local and
\[
 R\subseteq D^*\quad\text{or}\quad R\subseteq D^*b;
\]
in all other cases its decision problem is NP-complete
(Theorem~\ref{thm:regular-classification}). The alternatives are global:
$R=\{d\}$ and $R=\{db\}$ are tractable, while their union is hard.
The infinite language $d^*b$ is tractable, whereas $db^+$ is hard.
Taking $R=b^*$ establishes NP-completeness for $ab^*c\mid ba$ and hence
settles the set-semantics complexity of the example singled out in~\cite{rpq}.

For tractable local interiors, minimum cuts charge shared facts once; three
reductions with optimum-preserving path replacements give the hard local cases.
The letter-Cartesian characterization and four-legged theorem yield nonlocal
hardness. A uniform algorithm handles explicit DFAs and binary-encoded rational
costs in the tractable cases; the same boundary holds for bags. In Lean, we
mechanize the encoded physical-fact classification and six exact-value
identities (Section~\ref{sec:methods}).

\section{Preliminaries}

Fix a finite alphabet $\Sigma$. A database $G=(V,E)$ is a set of facts
$E\subseteq V\times\Sigma\times V$; labels distinguish facts on the same
ordered pair. A witness for $L$ is a directed walk labeled by a word in $L$.
We use arbitrary-walk semantics~\cite{angles2017foundations}: vertices and
facts may repeat, unlike simple-path semantics~\cite{mendelzonwood1995};
both endpoints are existentially quantified.
For $\eps\notin L$, define
\[
 \rhoL{L}(G)=\min\{|F|:F\subseteq E,\ G-F\text{ has no }L\text{-walk}\}.
\]
For fixed regular $L$, $\Res(L)$ asks whether $\rhoL{L}(G)\le k$ and is
in NP by product-automaton reachability~\cite{abo2025}, without a bound on
walk length. Our hardness reductions target this threshold problem by many-one
maps and imply NP-hardness of exact minimization.

Throughout, $a,b,c$ and any additional named letter $d$ are distinct.
Interior alphabets contain $b$ and avoid $a,c$. Facts outside the query
alphabet occur in no witness and need not be deleted.

Following Pin~\cite[Chapter III, Section 5.1]{pin2025automata} (see also~\cite{berstelpin1996}), a local
language (in particular, this is not the broader notion of a locally testable language) $R\subseteq B^*$ is specified by initial letters $I$, final
letters $F$, allowed adjacent pairs $T\subseteq B^2$, and a bit recording
$\eps\in R$. A nonempty word is accepted exactly when its first and last
letters and all adjacent pairs meet these conditions. Put $P=\{0\}\cup B$,
where $0$ denotes the state immediately after the initial $a$. Set
\[
\Pred(\ell)=\{0:\ell\in I\}\cup\{p\in B:(p,\ell)\in T\},
\quad \Acc=F\cup\{0:\eps\in R\}.
\]
Here set-builder expressions with a false condition denote the empty set.

In weighted set resilience, fact $e$ has nonnegative rational deletion cost
$\lambda_e$. In bag resilience, $e$ has positive integer multiplicity $\mu_e$
and cost counts removed copies; Boolean truth depends only on the support.
Numerical inputs are binary encoded, and the two cost models remain distinct.
The classification concerns fixed-query data complexity. For tractable cases,
the uniform algorithm is jointly polynomial in the explicit DFA and database sizes.
\section{Classification and proof strategy}\label{sec:classification}
\begin{theorem}[All regular interiors]\label{thm:regular-classification}
For every fixed regular $R\subseteq B^*$, $\Res(aRc\mid ba)$ is in
PTIME when $R$ is local and satisfies $\bigl(R\subseteq D^*\ \text{or}\ R\subseteq D^*b\bigr)$,
where $D=B\setminus\{b\}$. In all other cases it is
NP-complete. Given an explicit DFA for $R$, the applicable side of this
classification can be determined in polynomial time.
\end{theorem}

\begin{table}[t]
\centering
\caption{Why both locality and a single global containment are necessary.
Here $B=\{b,d\}$ and $D=\{d\}$.}
\label{tab:boundary}
\begin{tabular}{llll}
\toprule Interior $R$ & Local? & Containment or obstruction & Complexity \\\midrule
$\{d\}$ & yes & $R\subseteq D^*$ & PTIME \\
$\{db\}$, $d^*b$ & yes & $R\subseteq D^*b$ & PTIME \\
$\{d,db\}$ & yes & mixed absent and final $b$ & NP-complete \\
$db^+$ & yes & nonfinal $b$ is possible & NP-complete \\
$\{dd\}$ & no & $R\subseteq D^*$ alone is insufficient & NP-complete \\
\bottomrule
\end{tabular}
\end{table}

The containments are global alternatives, as illustrated in
Table~\ref{tab:boundary}. Section~\ref{sec:algorithms} proves the algorithmic
claims. For local $R$, each of the following language conditions certifies
hardness.
\begin{samepage}
\begin{description}
\item[Insertion.] $u,q\in D^*$ and $v\in B^*$ satisfy $uv,uqbv\in R$.
\item[Serial slice.] $u\in D^*$ and $v\in B^+$ satisfy
  $R\cap ub^*v=\{ubv\}$.
\item[Separated branches.] $x\in D^*$ and $y\in D^+$ satisfy $xb,y\in R$.
\end{description}
\end{samepage}
Each certifies unit-cost set NP-hardness on loop-free databases. The
insertion, serial, and branching certificates respectively use the source and
transfer pairs Theorems~\ref{thm:star} and~\ref{thm:insertion},
Theorems~\ref{thm:abdc} and~\ref{thm:extended-slice}, and
Theorems~\ref{thm:branch} and~\ref{thm:branch-transfer}. The local case
analysis below proves that these certificates are exhaustive.

\begin{theorem}[All local interiors]\label{thm:local-classification}
Let $B$ be any finite alphabet containing $b$ and avoiding distinct $a,c$,
and put $D=B\setminus\{b\}$. For fixed local $R\subseteq B^*$,
$\Res(aRc\mid ba)$ is in PTIME if
\[
 R\subseteq D^*\quad\text{or}\quad R\subseteq D^*b.
\]
In every other case it is NP-complete, even on loop-free databases.
\end{theorem}
\begin{proof}
If $R\subseteq D^*$, then $aRc$ is local and $b$ is fresh, so the
published one-dangling result~\cite[Proposition 7.10]{rpq} applies;
empty $R$ leaves only $ba$. If $R\subseteq D^*b$, its right quotient
$K=R/b=\{u\in B^*:ub\in R\}$ is local over $D$, as described after Theorem~\ref{thm:cut},
so that theorem applies.

Suppose neither containment holds. First assume an accepted word has a
nonfinal occurrence of $b$, and split at its first $b$ as $ubv$, with $u\in D^*$
and $v\in B^+$. Choosing the first $b$ ensures that $u$ is $b$-free.
Its nonfinal position ensures that $v$ is nonempty, as the serial
slice construction requires. If $uv\in R$, Theorem~\ref{thm:insertion} applies with
$q=\eps$. Otherwise, if $(b,b)$ is an allowed local transition, $ubbv$
is accepted as well: duplicating this $b$ preserves both endpoint letters
and adds only the allowed adjacency $bb$. Apply insertion to the accepted
pair $u(bv),ub(bv)$. If $bb$ is not allowed, every $ub^k v$ for $k\ge2$
is rejected. The case $k=0$ was excluded, while $k=1$ is accepted.
Hence $R\cap ub^*v=\{ubv\}$, and Theorem~\ref{thm:extended-slice}
applies with $q=\eps$.

It remains to consider the case in which every accepted word containing
$b$ has exactly one occurrence of $b$, at its end. Choose such a word $xb$, $x\in D^*$. Since $R$ is not
contained in $D^*b$, also choose $y\in R\cap D^*$. If $y=\eps$,
insertion applies with $u=v=\eps,q=x$. Otherwise separated branches
applies to $xb,y$. This exhausts all cases, and the source theorems give
unit-cost set hardness for every finite internal alphabet $B$.
\end{proof}

The certificates also give explicit explanations for small hard languages.
For example, $\{d,db\}$ and $\{\eps,db\}$ are both hard. Insertion
uses $(u,q,v)=(d,\eps,\eps)$ and $(\eps,d,\eps)$ respectively;
$db^*$ uses the first triple, while $db^+$ uses $(d,\eps,b)$.

\begin{proof}[Proof of Theorem~\ref{thm:regular-classification}]
Theorem~\ref{thm:local-classification} handles local $R$.
For nonlocal $R$, we derive hardness from the published four-legged criterion.
By the letter-Cartesian characterization~\cite[Proposition 3.7]{rpq},
there exist $\ell\in B$ and $\alpha,\beta,\gamma,\delta\in B^*$
with $\alpha\ell\beta,\gamma\ell\delta\in R$ but
$\alpha\ell\delta\notin R$.
The language $aRc\mid ba$ is infix-free: words in $aRc$ have their only $a$
at the start and their only $c$ at the end, and $ba$ is not an infix of
any word in $aRc$. The four nonempty legs
$a\alpha,\beta c,a\gamma,\delta c$ consequently witness that this
language is four-legged. Their rejected splice starts in $a$ and ends
in $c$, so it cannot equal $ba$.
The published four-legged theorem~\cite[Theorem 5.3]{rpq} gives set
NP-hardness. Regularity gives NP membership by reachability.

For the meta-decision claim, locality testing from a DFA is polynomial
by~\cite[Proposition 3.14]{rpq}: form the local hull from the possible
first letters, last letters, adjacent pairs, and empty-word acceptance,
then test DFA equivalence. The two containments are checked by products
with constant-state monitors for $D^*$ and $D^*b$. Proposition~\ref{prop:uniform}
gives the explicit construction and also solves the recognized polynomial cases.
\end{proof}

In particular, replacing the two containments by
$R\subseteq D^*\cup D^*b$ would incorrectly declare $\{d,db\}$ tractable.
\section{Polynomial algorithms and input encodings}\label{sec:algorithms}
We first express resilience as a minimum state-assignment cost.
Two cut networks then implement this objective, followed by deletion-set
recovery and an analysis of the uniform algorithm.

\subsection{An exact objective with one cost per fact}
An assignment proposes reachable prefix states; it need not equal
actual reachability. The reverse construction uses exact reachable states.
An incoming-$b$ bit constrains the $ba$ branch. Each fact contributes one
violation indicator, regardless of how many states it propagates.
\begin{lemma}[Exact local-state formulation]\label{lem:local}
Let $a,c\notin B$ be distinct and $b\in B$. Give each vertex bits
$S_{v,p}$ for $p\in P$ and $t_v$, with $S_{v,b}\le t_v$. For each fact
assign one violation indicator:
\begin{align*}
a(u,v)&:\quad\one{t_u\lor\neg S_{v,0}},\\
\ell(u,v),\ \ell\in B\setminus\{b\}&:\quad
 \one{\neg S_{v,\ell}\land\bigvee_{p\in\Pred(\ell)}S_{u,p}},\\
b(u,v)&:\quad
 \one{\neg t_v\lor(\neg S_{v,b}\land\bigvee_{p\in\Pred(b)}S_{u,p})},\\
c(u,v)&:\quad\one{\bigvee_{p\in\Acc}S_{u,p}}.
\end{align*}
The minimum sum equals $\rhoL{aRc\mid ba}(G)$. Each vertex has $3\cdot2^{|B|}$ admissible state assignments.
\end{lemma}
\begin{proof}
Given an assignment, delete every fact with a nonzero indicator.
Every surviving $a$-head $v$ has $S_{v,0}=1$. Along each surviving internal
fact, the required states propagate to its head. A surviving $c$-tail
has no accepting state, so no $aRc$ witness remains. Every surviving
$b$-head has $t=1$, whereas every surviving $a$-tail has $t=0$.
Thus no $ba$ witness remains either.

Conversely, start from a feasible residual database. Let $S$ record exact
product-automaton reachability from its surviving $a$-heads, and let $t$
record the presence of an incoming $b$. Then $S_{v,b}\le t_v$.
Feasibility implies that every retained fact has zero violation.
Writing $C$ for the sum of indicators, the first construction gives
$\rho\le C$ for every assignment; the second gives $\min C\le |F|$
for every feasible deletion set $F$. The optima are therefore equal.
Propagation and reachability closure apply to arbitrary walks, including
cycles and repeated facts. Neither direction assumes simple paths or
bounded length, and empty interiors are included.
\end{proof}

The same argument applies to the smaller state systems used below.
It also applies to nonnegative costs: multiply each indicator by the cost
of its fact. Deleting violations then costs exactly the objective value,
while all retained facts still contribute zero. A fact is charged once,
regardless of how many witnesses use it.
\subsection{Interiors ending in a single reused letter}

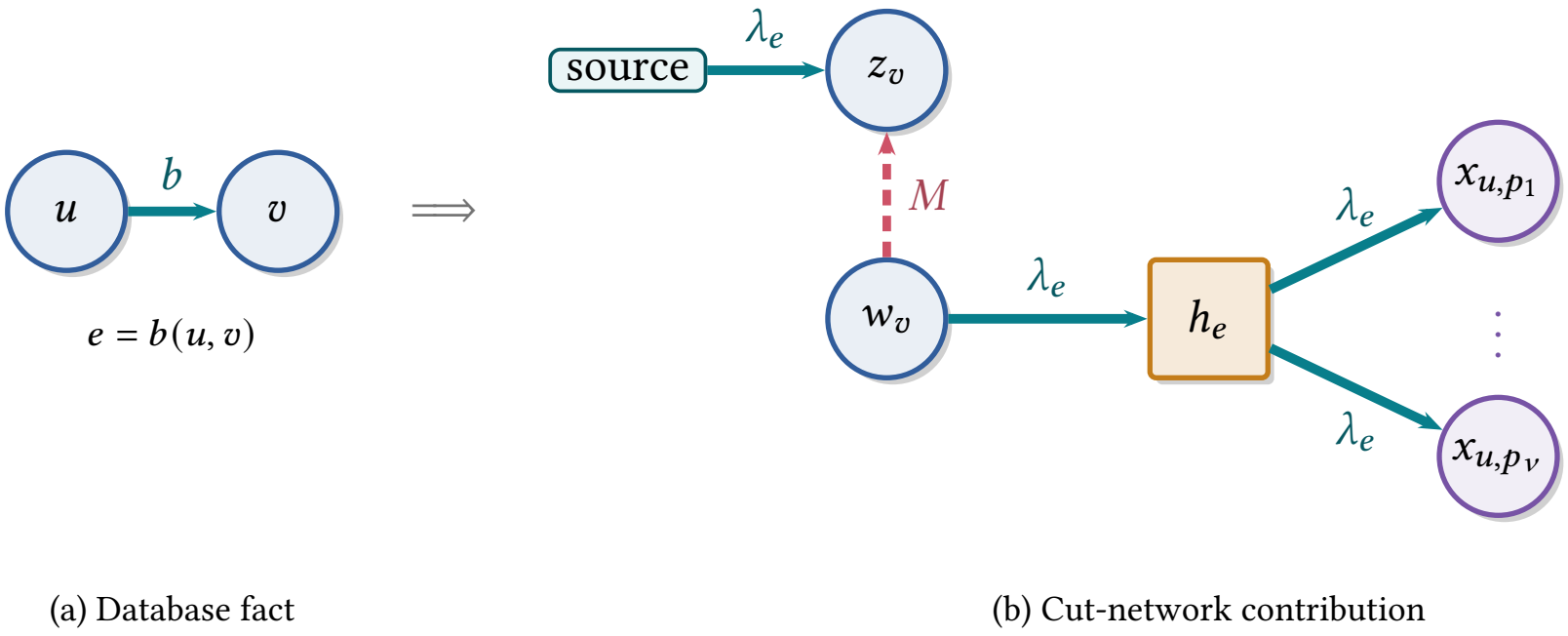
\begin{figure}[t]
\centering
\definecolor{cutTeal}{HTML}{087E8B}
\definecolor{cutCoral}{HTML}{CE5267}
\definecolor{cutBlue}{HTML}{315D9B}
\definecolor{cutViolet}{HTML}{7753A5}
\definecolor{cutGold}{HTML}{C47D1A}
\begin{tikzpicture}[
  font=\small,
  soft node shadow/.style={drop shadow={shadow xshift=1.2pt, shadow yshift=-1.3pt, fill=black!65, opacity=.28}},
  state/.style={soft node shadow, circle, draw=cutBlue, line width=1.0pt, fill=cutBlue!10,
    minimum size=8mm, inner sep=1pt, text=black},
  accept/.style={soft node shadow, circle, draw=cutViolet, line width=1.0pt, fill=cutViolet!10,
    minimum size=8mm, inner sep=1pt, text=black},
  helper/.style={soft node shadow, rectangle, rounded corners=1.2pt, draw=cutGold, line width=1.0pt,
    fill=cutGold!16, minimum size=8mm, inner sep=1pt, text=black},
  terminal/.style={draw=cutTeal!70!black, rounded corners=2pt, fill=cutTeal!8,
    line width=.7pt, inner xsep=3pt, inner ysep=2pt, text=black},
  fact/.style={draw=cutTeal, line width=1.85pt, -{Stealth[length=4.5pt]}},
  constraint/.style={draw=cutCoral, line width=1.65pt, densely dashed,
    -{Stealth[length=4.5pt]}}]
  \node[state] (input-u) {$u$};
  \node[state, right=.6cm of input-u] (input-v) {$v$};
  \draw[fact] (input-u) -- node[above, text=cutTeal!70!black] {$b$} (input-v);
  \path (input-u) -- node[coordinate] (input-mid) {} (input-v);
  \node[font=\scriptsize, below=6mm of input-mid] (fact-label) {$e=b(u,v)$};
  \node[right=.35cm of input-v, text=black!55] (maps) {$\Longrightarrow$};
  \node[terminal, above right=.6cm and .35cm of maps] (source) {$\mathrm{source}$};
  \node[state, right=.8cm of source] (z) {$z_v$};
  \node[state, below=.85cm of z] (w) {$w_v$};
  \node[helper, right=1.35cm of w] (h) {$h_e$};
  \node[accept, above right=.22cm and 1.25cm of h] (x1) {$x_{u,p_1}$};
  \node[accept, below right=.22cm and 1.25cm of h] (xn) {$x_{u,p_\nu}$};
  \draw[fact] (source) -- node[above, text=cutTeal!70!black] {$\lambda_e$} (z);
  \draw[constraint] (w) -- node[right, text=cutCoral!80!black] {$M$} (z);
  \draw[fact] (w) -- node[above, text=cutTeal!70!black] {$\lambda_e$} (h);
  \draw[fact] (h) -- node[above, text=cutTeal!70!black] {$\lambda_e$} (x1);
  \draw[fact] (h) -- node[below, text=cutTeal!70!black] {$\lambda_e$} (xn);
  \path (x1) -- node[text=cutViolet] {$\vdots$} (xn);
  \coordinate (panel-baseline) at ([yshift=-4mm]xn.south);
  \node[font=\scriptsize, anchor=north] (panel-b) at (h |- panel-baseline) {(b) Cut-network contribution};
  \node[font=\scriptsize, anchor=base] at (input-mid |- panel-b.base) {(a) Database fact};
\end{tikzpicture}
\caption{(a) A database fact $e=b(u,v)$ and (b) its cut-network contribution,
shown for $\Acc=\{p_1,\ldots,p_\nu\}$ with $\nu\ge2$. The dashed capacity-$M$ arc
is shared at $v$ and enforces $w_v\le z_v$; the square helper is private
to $e$. Solid arcs have capacity $\lambda_e$ ($\lambda_e=1$ for unit costs).
For fewer accepting states, omit the extra helper arcs.}
\Description{A b-labeled database edge from u to v is shown beside its cut-network
contribution. A source to z arc and a w to helper star carry one fact weight.
A large-capacity w to z arc prevents simultaneous charges.}
\label{fig:cut}
\end{figure}

For $R=Kb$ with $K\subseteq D^*$, each accepted interior ends in its only
$b$. A $b$ fact can complete the interior and precede an $a$ in $ba$; the cut
combines both deletion reasons into one cost. Three compatible states at its
head make the charges mutually exclusive.
\begin{theorem}\label{thm:cut}
Let $D$ avoid distinct $a,b,c$ and let $K\subseteq D^*$ be local.
Then $\rhoL{aKbc\mid ba}$ is computable by one polynomial-size minimum cut.
The construction also handles nonnegative rational per-fact weights.
\end{theorem}
\begin{proof}
Take $\Pred,\Acc$ from the local presentation of $K$.
Use prefix bits $S_{v,p}$ for $p\in P=\{0\}\cup D$, a bit $r_v$ for
reachability after $aKb$, and the incoming-$b$ bit $t_v$, with $r_v\le t_v$.
A retained $a(u,v)$ requires $t_u=0,S_{v,0}=1$; a retained $d(u,v)$ requires
$S_{u,p}\le S_{v,d}$ for every $p\in\Pred(d)$; a retained $b(u,v)$ requires
$t_v=1$ and $S_{u,p}\le r_v$ for $p\in\Acc$; and a retained $c(u,v)$ requires
$r_u=0$. The reachability argument of Lemma~\ref{lem:local} proves exactness,
including $r\le t$ in the reverse direction.

A completed $aKb$ prefix has an incoming $b$, so $(t_v,r_v)$ is one of
$(0,0),(1,0),(1,1)$. Write $x_{v,p}=1-S_{v,p}$, $z_v=t_v$, and
$w_v=t_v-r_v$. The constraint $w_v\le z_v$ means $z_v=0$ forces $w_v=0$,
so the two reasons to delete a $b$ fact cannot both be charged.
Let source-side membership in the cut mean 1.
Add a capacity-$M$ arc $w_v\to z_v$, where $M=|E|+1$. Each database fact
contributes the unit-capacity arcs below. A helper $h$ is private to its fact;
Figure~\ref{fig:cut} shows the $b$ case and its shared constraint.
\begin{center}
\begin{tabular}{ll}
\toprule Fact & Arcs \\\midrule
$a(u,v)$ & $x_{v,0}\to\mathrm{sink}$, $z_u\to x_{v,0}$ \\
$d(u,v)$ & $x_{v,d}\to h$, $h\to x_{u,p}$ for $p\in\Pred(d)$ \\
$b(u,v)$ & $\mathrm{source}\to z_v$, $w_v\to h$, $h\to x_{u,p}$ for $p\in\Acc$ \\
$c(u,v)$ & $z_u\to w_u$ \\\bottomrule
\end{tabular}
\end{center}
To verify the cost of a fact, fix $x,z,w$ and choose the cheaper side
for its helper. The resulting costs for $d$ and $b$ are
\begin{align*}
&\min\left(x_{v,d},\sum_{p\in\Pred(d)}(1-x_{u,p})\right),\\
&1-z_v+\min\left(w_v,\sum_{p\in\Acc}(1-x_{u,p})\right).
\end{align*}
The second expression never charges twice: $z_v=0$ forces $w_v=0$.
The $a$ and $c$ costs are $x_{v,0}\vee z_u$ and $z_u-w_u$.
These are exactly the single-fact violation costs above, including empty
predecessor or accepting sets. Helpers are private to facts, so they minimize
independently.

The all-zero $x,z,w$ assignment costs at most $|E|$, hence an optimal cut
never cuts an $M$-arc. Conversely, each allowed labeling extends to a cut
with its exact objective value.

Recover a deletion set from the assignment by removing precisely the
violating database facts, rather than the individual cut arcs. There are at most
$|V|(|D|+3)+|E|+2$ network vertices and
$O(|V|+|E|(|D|+1))$ arcs. By max-flow/min-cut~\cite{ford1956},
a polynomial maximum-flow algorithm gives the claim, also for an explicit
local presentation. Dinic's algorithm uses $O(N^2 A)$ arithmetic operations
for network sizes $N,A$~\cite{dinitz2006}.

For weights $\lambda_e\ge0$, multiply each unit arc of fact $e$ by
$\lambda_e$ and set $M=1+\sum_e\lambda_e$. The same identities and deletion
maps apply, including for zero weights. For binary-encoded rational weights,
scale capacities by the product of the input denominators.

The product has bit length at most one plus the sum of denominator bit lengths;
capacities, sums, and residuals thus have polynomial bit length, giving
polynomial bit complexity.

Parallel network arcs may have their capacities added; they represent costs
in the auxiliary network, not duplicate database facts.
\end{proof}

If local $R\subseteq(B\setminus\{b\})^*b$, then $K=R/b$ is local:
restrict initial letters and transitions to $B\setminus\{b\}$, accept the
predecessors of $b$, and include $\eps$ exactly when $b\in R$.
The empty language leaves only $ba$. The construction therefore applies
to arbitrary local prefixes, including prefixes with branching.

\subsection{Interiors without the reused letter}
The tractability of local $R\subseteq D^*$ is already the one-dangling
case of~\cite[Proposition 7.10]{rpq}: $aRc$ is local and the added $ba$
contains fresh $b$. We give an explicit network for this case to obtain
one uniform algorithm with a polynomial bit-complexity bound.

\begin{proposition}[The $b$-free network]\label{prop:fresh-cut}
For local $R\subseteq D^*$, weighted resilience of $aRc\mid ba$ is
computable by one cut with at most $n(k+2)+m+2$ vertices and $(k+2)m$
arcs, where $n=|V|$, $m=|E|$, and $k=|D|$.
\end{proposition}
\begin{proof}
Take $\Pred,\Acc$ from the local presentation of $R$ over $D$.
Use prefix reachability bits $S_{v,p}$ for $p\in\{0\}\cup D$ and an
incoming-$b$ bit $t_v$, with no constraint between them. A surviving $a$
requires $t_u=0,S_{v,0}=1$; a $d$ propagates the prefix states; a $b$
requires $t_v=1$; and a $c$ requires all accepting prefix bits at its tail
to be zero. The two directions of Lemma~\ref{lem:local} establish exactness for
these conditions as well.
Set $x=1-S,z=t$, with source-side membership equal to 1. Each fact $e$
adds the following arcs, each of capacity $\lambda_e$:
\begin{center}
\begin{tabular}{ll}
\toprule Fact & Arcs \\\midrule
$a(u,v)$ & $x_{v,0}\to\mathrm{sink}$, $z_u\to x_{v,0}$ \\
$d(u,v)$ & $x_{v,d}\to h_e$, $h_e\to x_{u,p}$ for $p\in\Pred(d)$ \\
$b(u,v)$ & $\mathrm{source}\to z_v$ \\
$c(u,v)$ & $\mathrm{source}\to h_e$, $h_e\to x_{u,p}$ for $p\in\Acc$ \\
\bottomrule
\end{tabular}
\end{center}
For fixed $x,z$, minimizing a private helper gives respectively
$\lambda_e\min(x_{v,d},\sum_{p\in\Pred(d)}(1-x_{u,p}))$ and
$\lambda_e\min(1,\sum_{p\in\Acc}(1-x_{u,p}))$.
These are the corresponding single-fact violation costs.

The two $a$ arcs sum to $\lambda_e(x_{v,0}\vee z_u)$, never two charges, and the
$b$ arc costs $\lambda_e(1-z_v)$. Empty predecessor or accepting sets
produce zero, as required. Private helpers minimize independently.

Recover a deletion by removing exactly the violating facts. Every cut's
cost bounds that deletion from above, and a minimum labeling extends to
a cut of equal cost. Hence an optimal cut yields an optimal set of
database facts to delete.

There are $n(k+2)$ original variables, at most $m$ helpers and two terminals;
each fact adds at most $k+2$ arcs. Loops and zero weights need no special
case. In particular, empty $R$ gives a valid cut for $ba$ alone.
\end{proof}

\subsection{A uniform algorithm from an explicit DFA}
With the DFA also given as input, we recognize the tractable cases
and construct the appropriate local presentation and network.
\begin{proposition}\label{prop:uniform}
Given an explicit DFA for $R\subseteq B^*$, a database $G$, and
binary-encoded nonnegative rational fact costs, one can recognize the
polynomial side of Theorem~\ref{thm:regular-classification} and, on that
side, compute an optimal deletion value and set in polynomial bit time.
Writing $q$ for the DFA states after completion, $k=|B\setminus\{b\}|$, $n=|V|$ and
$m=|E|$, recognition takes $O(q(k+1)^2)$ elementary operations. The cut
uses at most $N=n(k+3)+m+2$ vertices and $A=n+(k+3)m$ arcs.
\end{proposition}
\begin{proof}
Complete the DFA with a rejecting sink if needed. Let $\delta,q_0,F_A$
be its transition function, initial state and accepting set, and let
$\mathcal R,\mathcal C$ be the reachable and coaccessible states.
Extract the first letters, last letters, and adjacent pairs that occur
in accepted words:
\begin{align*}
I&=\{\ell\in B:\delta(q_0,\ell)\in\mathcal C\},\\
F&=\{\ell\in B:\exists p\in\mathcal R,\ \delta(p,\ell)\in F_A\},\\
T&=\{(\ell,h)\in B^2:\exists p\in\mathcal R,\ \delta(\delta(p,\ell),h)\in\mathcal C\}.
\end{align*}
Together with the bit $[q_0\in F_A]$, these define the local hull $H$.
It has at most $|B|+2$ DFA states. Always $R\subseteq H$; if $R$ has
any local presentation, these actual features are contained in its allowed
features, so also $H\subseteq R$. Thus a DFA-product equivalence test
decides locality, as in~\cite[Proposition 3.14]{rpq}. Scanning the pairs
and the product takes $O(q(k+1)^2)$ time. Products with constant-state
monitors test $R\subseteq D^*$ and $R\subseteq D^*b$.

Once locality is verified, select the network by containment. If
$R\subseteq D^*$, restrict the hull to $D$ and use
Proposition~\ref{prop:fresh-cut}. If only the second holds, form $K=R/b$:
\[
 I_K=I\cap D,\qquad T_K=T\cap D^2,\qquad
 F_K=\{d\in D:(d,b)\in T,\ b\in F\},\qquad
 \eps\in K\ \Longleftrightarrow\ b\in I\cap F.
\]
For nonempty $u\in D^*$ these conditions say exactly $ub\in R$;
the last bit handles $u=\eps$. Hence $K$ is local and
Theorem~\ref{thm:cut} supplies the second network. Empty $R$ is handled
by the first branch. If recognition fails, return that classification;
the algorithm makes no promise to optimize a hard member.

Both networks satisfy the stated size bounds. Recover the violating
database facts from the cut; facts outside the query alphabet are retained.
To bound the bit complexity, clear all denominators by their product $Q$.
Its bit length is at most one plus the total denominator encoding length.
If $L$ is the total cost encoding length, each scaled cost and their sum
$W$ have $O(L+\log(m+2))$ bits.
For the $Kb$ network choose its constraint capacity $W+1$ after
scaling. A feasible cut costs at most $W$, so such an arc cannot be cut.
Dinic's $O(N^2A)$ arithmetic bound is independent of the values of these
capacities. Intermediate flows and residual capacities have polynomial bit
length, yielding polynomial bit time; divide the final value by $Q$.
This bound uses the explicit DFA and the two networks above.
It does not extend the input guarantee to succinct NFAs or regular expressions.
\end{proof}

\subsection{The same boundary under bag semantics}
\begin{corollary}\label{cor:bag}
For every fixed regular $R\subseteq B^*$, bag resilience of $aRc\mid ba$
has the same PTIME/NP-complete boundary as in
Theorem~\ref{thm:regular-classification}, also with binary-encoded integer
multiplicities. The tractable side has the uniform algorithm of
Proposition~\ref{prop:uniform}.
\end{corollary}
\begin{proof}
A partial removal that leaves at least one copy of a fact does not change
the support and hence cannot affect Boolean RPQ truth. From any feasible
bag deletion retain only removals that exhaust a fact; the support is
unchanged and the cost does not increase. Thus the bag optimum equals
weighted set resilience with $\lambda_e=\mu_e$. The two cut networks
give the polynomial side, and all set-hardness instances transfer with
multiplicity one. For NP membership, a certificate specifies which database
facts are exhausted. Their binary multiplicities can be summed and compared
with the threshold in polynomial bit time; product reachability checks the
residual support, establishing NP membership.
\end{proof}
The bag model of~\cite[Section 2]{rpq} uses binary multiplicities, but its
stated RAM upper bounds additionally assume polynomially bounded numeric
values. Our explicit scaling argument supplies the unrestricted bit bound
needed here. The general bag framework also supports binary encodings
\cite[Remarks 7.16, 7.20, and 8.23]{vcsp}. Our corollary identifies the
same explicit language boundary under set and bag semantics.
\section{Three hardness reductions}\label{sec:seeds}
We reduce from Max-Cut on simple unweighted undirected graphs, whose
threshold problem is NP-complete~\cite[Theorem 1.2]{garey1976}. The serial
construction supplies a source for a prescribed interior with a nonempty
suffix; the branching construction supplies two alternative interiors.
The third construction proves hardness of $ab^*c\mid ba$ even without a
$bb$ walk, allowing the insertion transfer to realize two interiors at once.
All three use loop-free set databases. Their exact objectives add per-fact costs;
once shared states are fixed, the private coordinates of different groups
can be optimized independently.
\paragraph{Composition by conditional minimization.}
Suppose the facts of an assembled database partition into boundary facts and
groups $E_1,\ldots,E_k$. A group $E_i$ reads shared boundary coordinates
$\xi$ and private coordinates $\eta_i$, and different groups have disjoint
private vertices. The allowed states impose only per-vertex restrictions.
For the exact global objective, write
\[
 C(\xi,\eta_1,\ldots,\eta_k)
 =C_{\partial}(\xi)+\sum_i C_i(\xi,\eta_i).
\]
For every allowed $\xi$, the private domains form a Cartesian product, so
\[
 \min_{\eta_1,\ldots,\eta_k} C
 =C_{\partial}(\xi)+\sum_i\min_{\eta_i}C_i(\xi,\eta_i).
\]
We minimize over $\xi$. The exact global objective accounts for cross-group
witnesses without requiring disjoint witness sets.

\subsection{A reduction for a nonempty suffix}

The internal $b$ in $abdc$ permits a preference for two boundary states.
Private repetitions enforce that preference with distinct unit-cost facts;
$a$ facts between boundaries then encode a cut.
\begin{theorem}\label{thm:abdc}
$\Res(abdc\mid ba)$ is NP-complete on loop-free databases.
For a simple undirected graph $H$ with $n$ vertices and $m$ edges, the
construction below has $17n+64m$ vertices, $23n+94m$ distinct facts, and
\begin{equation}\label{eq:abdc}
 \rhoL{abdc\mid ba}(G_H)=4n+18m-\MC(H).
\end{equation}
\end{theorem}

\begin{samepage}
\begin{lemma}[State costs for the serial pattern]\label{lem:serial}
Use bits $(s,r,t,p)$ at each vertex, with $r\le t$, and costs
\[
A(x,y)=\one{t_x\lor\neg s_y},\qquad
B(x,y)=\one{\neg t_y\lor(s_x\land\neg r_y)},
\]
\[
D(x,y)=\one{r_x\land\neg p_y},\qquad C(x,y)=p_x.
\]
Their minimum sum equals resilience for $abdc\mid ba$.
\end{lemma}
\end{samepage}
\begin{proof}
The bits $s,r,t,p$ record reachability after $a$, after $ab$, incoming
$b$, and reachability after $abd$, respectively. Deleting violations
excludes both words. Conversely, exact reachability in a feasible residual
database makes every retained fact satisfy its condition and gives $r\le t$.
The two inequalities follow as in Lemma~\ref{lem:local}.
\end{proof}

\begin{lemma}[Private two-state preference]\label{lem:preference}
There is a private unary gadget $U(x)$ with 16 private vertices and 23 facts
whose optimized costs, in the $(s,r,t)$ order
\[
0=(0,0,0),\ 1=(0,0,1),\ 2=(0,1,1),\
3=(1,0,0),\ 4=(1,0,1),\ 5=(1,1,1),
\]
are $(4,6,5,5,7,4)$. It does not read $p_x$.
\end{lemma}
\begin{proof}
Fresh $P,q_1,q_2$ with $a(P,y),a(P,q_1),a(P,q_2)$ realize $1-s_y$:
$t_P=0$ permits $s_{q_1}=s_{q_2}=1$, whereas $t_P=1$ costs three.
Fresh $h,q$ with $d(x,h),d(y,h),c(h,q)$ realize
$\min_{p_h}((r_x+r_y)(1-p_h)+p_h)=r_x\vee r_y$.

Let $G_1(x)$ use a fresh $y$, $a(y,x),b(y,x)$ and the first unary gadget.
Let $G_2(x)$ use a fresh $y$, $a(x,y),b(x,y),b(y,x)$, that unary gadget,
and a fresh realization of $r_x\vee r_y$. To compute their costs, fix the state of $x$ and minimize over the
private state of $y$:
\begin{align*}
G_1(x)&=\min_y\{A(y,x)+B(y,x)+1-s_y\},\\
G_2(x)&=\min_y\{A(x,y)+B(x,y)+B(y,x)+(r_x\vee r_y)+1-s_y\}.
\end{align*}
Substitution of the six stated states gives
\begin{center}
\begin{tabular}{lrrrrrr}\toprule
 &0&1&2&3&4&5\\\midrule
$G_1$&2&2&1&1&1&0\\
$G_2$&1&2&2&2&3&2\\
$U=G_1+2G_2$&4&6&5&5&7&4\\\bottomrule
\end{tabular}
\end{center}
Evaluating these formulas on the six states gives the complete table.
No boundary state is assumed fixed. The two $G_2$ copies use disjoint
private vertices.
$G_1$ has four private vertices and five facts; $G_2$ has six and nine.
The unused $p_x,p_y$ bits are independent of $p_h$, so the asserted minima
are jointly attainable.
\end{proof}

\begin{proof}[Proof of Theorem~\ref{thm:abdc}]
For each source vertex $x$ add $2\deg_H(x)+1$ private copies of $U(x)$.
For each source edge $\{x,y\}$ add $a(x,y)$ and $a(y,x)$.
If $x$ is not in state 0 or 5, changing it to 0 and reoptimizing its private
gadgets saves at least $2\deg_H(x)+1$. Only $2\deg_H(x)$ external facts
can increase, each by at most one. Thus every optimum uses states 0 and 5
at original vertices. On these states a bidirectional $a$-pair costs two
when equal and one otherwise. Since $\sum_x(2\deg_H(x)+1)=n+4m$,
the objective is $4(n+4m)+2m-\MC(H)$, proving~\eqref{eq:abdc}.

Fresh vertices give the claimed counts, distinct triples, and no loops.
The threshold is $4n+18m-k$ for a Max-Cut threshold $k$.
The composition rule applies to the exact objective of
Lemma~\ref{lem:serial}, so walks crossing gadget boundaries do not add
unaccounted costs.
\end{proof}

\subsection{A reduction for two separated interiors}

Here a five-fact construction saves one deletion for a particular
boundary assignment. Opposite copies reward unequal boundary bits, encoding
Max-Cut without unary forcing.
\begin{theorem}\label{thm:branch}
$\Res(abc\mid adc\mid ba)$ is NP-complete on loop-free databases.
There is a construction $J_H$ with $n+8m$ vertices and $10m$ distinct facts such that
\begin{equation}\label{eq:branch}
 \rhoL{abc\mid adc\mid ba}(J_H)=4m-\MC(H).
\end{equation}
For every regular $R\subseteq B^*$ containing distinct one-letter words $b,d$,
with fresh $a,c$, $\Res(aRc\mid ba)$ is likewise NP-complete.
\end{theorem}

\begin{lemma}[Eight-state formulation]\label{lem:branch}
Give each vertex independent bits $(s,q,t)$ and use costs
\begin{align*}
A(x,y)&=\one{t_x\lor\neg s_y},&
B(x,y)&=\one{\neg t_y\lor(s_x\land\neg q_y)},\\
D(x,y)&=\one{s_x\land\neg q_y},& C(x,y)&=q_x.
\end{align*}
Their minimum sum equals resilience for $abc\mid adc\mid ba$.
\end{lemma}
\begin{proof}
The bits mean reachability after $a$, after $a(b\mid d)$, and incoming $b$.
Propagation proves feasibility after deleting violations; exact residual
reachability proves the converse inequality. There is no restriction $q\le t$:
an $ad$ prefix need not have incoming $b$.
\end{proof}

\begin{lemma}[Five-fact binary gadget]\label{lem:five}
For boundary vertices $x,y$ take fresh $p,k,v,z$ and facts
\[
 a(p,k),\quad b(k,v),\quad a(v,x),\quad d(y,v),\quad c(v,z).
\]
Its optimized cost is $F(s_x,s_y)=2-s_x(1-s_y)$, independent of all
other boundary coordinates.
\end{lemma}

\begin{figure}[ht]
\centering
\definecolor{edgeA}{HTML}{2876B1}
\definecolor{edgeB}{HTML}{D27524}
\definecolor{edgeC}{HTML}{875CB1}
\definecolor{edgeD}{HTML}{1B9889}
\definecolor{nodeInk}{HTML}{273747}
\definecolor{costGold}{HTML}{F9D77C}
\begin{tikzpicture}[
  font=\small,
  soft node shadow/.style={drop shadow={shadow xshift=1.2pt, shadow yshift=-1.3pt, fill=black!65, opacity=.28}},
  private/.style={soft node shadow, circle, draw=nodeInk, line width=.8pt, fill=white,
    minimum size=8mm, inner sep=1pt, text=black},
  sharedX/.style={soft node shadow, rectangle, rounded corners=1pt, draw=edgeA, line width=1pt,
    fill=edgeA!13, minimum size=8mm, inner sep=1pt, text=black},
  sharedY/.style={soft node shadow, rectangle, rounded corners=1pt, draw=edgeC, line width=1pt,
    fill=edgeC!13, minimum size=8mm, inner sep=1pt, text=black},
  fact/.style={line width=1.85pt, -{Stealth[length=4.5pt]}}]
  \node[private] (p) {$p$};
  \node[private, right=1.0cm of p] (k) {$k$};
  \node[private, right=1.0cm of k] (v) {$v$};
  \node[sharedX, right=1.0cm of v] (x) {$x$};
  \node[sharedY, above=.65cm of v] (y) {$y$};
  \node[private, below=.65cm of v] (z) {$z$};
  \draw[fact, edgeA] (p) -- node[above, text=edgeA!85!black] {$a$} (k);
  \draw[fact, edgeB] (k) -- node[above, text=edgeB!85!black] {$b$} (v);
  \draw[fact, edgeA] (v) -- node[above, text=edgeA!85!black] {$a$} (x);
  \draw[fact, edgeD] (y) -- node[left, text=edgeD!80!black] {$d$} (v);
  \draw[fact, edgeC] (v) -- node[left, text=edgeC!85!black] {$c$} (z);
  \node[anchor=west, right=.85cm of x, inner sep=0pt] (cost) {%
    \setlength{\tabcolsep}{5pt}%
    \begin{tabular}{c|cc}
      $F(s_x,s_y)$ & \multicolumn{2}{c}{\textcolor{edgeC}{$s_y$}}\\
      \textcolor{edgeA}{$s_x$} & $0$ & $1$\\\midrule
      $0$ & $2$ & $2$\\
      $1$ & \colorbox{costGold}{\strut$\mathbf{1}$} & $2$
    \end{tabular}};
  \node[below=1mm of cost, fill=edgeA!7, rounded corners=2pt,
    inner xsep=3pt, inner ysep=2pt] (formula) {$F(s_x,s_y)=2-s_x(1-s_y)$};
  \node[font=\scriptsize, below=5mm of z] (panel-a) {(a) Gadget};
  \node[font=\scriptsize, anchor=base] at (cost |- panel-a.base) {(b) Boundary cost};
\end{tikzpicture}
\caption{(a) Five-fact branching gadget and (b) its optimized boundary costs.
Squares $x,y$ are shared; circles are private. Edge colors distinguish the
fact labels, and the boundary colors match the table variables. The highlighted
$1$ marks the unique assignment with cost below two.}
\Description{Five labeled directed facts connect private p, k, v, z and
boundary x, y. The diagram lists the exact two-bit boundary cost table.}
\label{fig:branch}
\end{figure}

\begin{proof}
For the gadget in Figure~\ref{fig:branch}, set $t_p=0$. Minimizing $s_k$ in the first two facts gives
\[
\min_{s_k}\bigl(1-s_k+\one{\neg t_v\lor(s_k\land\neg q_v)}\bigr)=1-t_vq_v.
\]
No other fact reads those private coordinates. Writing $q=q_v,t=t_v$, the
remaining minimum is
\[
\min_{q,t}\{1-tq+\one{t\lor\neg s_x}+s_y(1-q)+q\}.
\]
For $q=0$ it attains $2-s_x+s_y$ at $t=0$; for $q=1$ it attains 2 at
$t=1$. Thus the value is $\min(2-s_x+s_y,2)=2-s_x(1-s_y)$.
The minimizing choices leave all unused coordinates free.
\end{proof}

\begin{proof}[Proof of Theorem~\ref{thm:branch}]
For each $\{x,y\}\in E(H)$ add one fresh gadget for $(x,y)$ and one for
$(y,x)$. Copies share only source vertices. Their private optima are independent
for fixed boundary labels and their sum is
$F(s_x,s_y)+F(s_y,s_x)=4-\one{s_x\ne s_y}$.
The exact objective in Lemma~\ref{lem:branch} applies to the composed graph,
including cross-copy $adc$ matches. Minimization gives~\eqref{eq:branch}; the threshold
map is $k\mapsto4m-k$. There are eight private vertices and ten distinct facts
per source edge, and no loops.

For the generalization, every $a$-head in this graph is a private $k$ or a
source vertex. Its only possible internal continuation is a $b$ edge from $k$
or a $d$ edge from a source vertex, ending at a private $v$. These $v$ vertices
are exactly the $c$-tails and have no outgoing internal edge. No $a$-head is
a $c$-tail. Thus in every deletion subgraph every $aB^*c$ walk has interior
exactly $b$ or $d$. If both belong to $R$, its query witnesses coincide with
those of $abc\mid adc\mid ba$. The witness sets therefore agree after every deletion, which proves
the general claim for all such $R$.
\end{proof}

\subsection{A four-state source with no consecutive b facts}
This four-state objective handles $ab^*c\mid ba$ on arbitrary databases.
The hardness construction has no $bb$ walk, allowing the insertion transfer
to control all target interiors.

\begin{theorem}\label{thm:star}
For $L_0=ab^*c\mid ba$, define bits $(s_v,t_v)$ and
\begin{align*}
C_G(s,t)={}&\sum_{a(u,v)\in E}\one{\neg s_v\lor t_u}
 +\sum_{b(u,v)\in E}\one{\neg t_v\lor(s_u\land\neg s_v)}
 +\sum_{c(u,v)\in E}s_u.
\end{align*}
Then $\rhoL{L_0}(G)=\min C_G(s,t)$. This minimization is NP-hard.
The decision problem is NP-complete even on loop-free graphs with no $bb$
walk. Consequently $\Res(aRc\mid ba)$ is NP-complete for any fixed regular
$R$ containing $\eps,b$.
\end{theorem}
\begin{proof}
For the equality, delete all violating facts. Surviving $a$-heads have $s=1$,
surviving $b$ edges cannot leave that set, and surviving $c$-tails have $s=0$.
The $t$ conditions exclude $ba$. Conversely, for a feasible residual graph
take $s$ as the closure of its $a$-heads under zero or more $b$ edges, and
take $t$ as its incoming-$b$ indicator. Every remaining fact has zero cost.

\paragraph{Enforcing a prescribed state.}
For hardness, write states as $0=00,1=01,2=10,3=11$.
A pin is a construction that forces a designated state in every optimum.
On four distinct
vertices $p_0,\ldots,p_3$, the six facts
\[
a(p_0,p_2),\ a(p_2,p_3),\ b(p_0,p_1),\ b(p_2,p_3),\
c(p_0,p_2),\ c(p_1,p_2)
\]
have zero cost exactly at states $(0,1,2,3)$: the $c$ facts force
$s_{p_0}=s_{p_1}=0$; the $a$ facts force $t_{p_0}=t_{p_2}=0$ and
$s_{p_2}=s_{p_3}=1$; the $b$ facts force $t_{p_1}=t_{p_3}=1$.
Suppose $P$ participates in $d$ external facts. Add $d+1$ fresh
copies sharing only $P=p_j$. If $P$ has another state, correcting it
and reoptimizing the copies saves at least $d+1$. External costs increase
by at most $d$, so every optimum assigns $P$ state $j$.

\paragraph{A preference for equal bits.}
For an original $x$, take fresh $P,Q,z_0,z_1,w$ and the six facts
\[
a(P,z_0),b(z_0,x),a(P,z_1),b(z_1,x),c(x,w),a(x,Q).
\]
The only external facts of $P$ are its two displayed $a$ facts, and
the only external fact of $Q$ is $a(x,Q)$. Three copies pin $P=0$ and
two pin $Q=3$, accounting for every affected external fact.
With these pins, minimizing each $z_i$ costs $1-s_xt_x$. The remaining
two facts cost $s_x+t_x$, giving
\[
 2(1-s_xt_x)+s_x+t_x=2+\one{s_x\ne t_x}.
\]
For example, the states $00,11$ each cost two, while $01,10$ each cost three.
Every repetition uses fresh auxiliaries.

\paragraph{Encoding the cut and excluding longer walks.} Give each source vertex $x$
$2\deg_H(x)+1$ repetitions and add $a(x,y),a(y,x)$ for each source edge.
An off-diagonal state has $s_x\ne t_x$. Correcting such a state and
reoptimizing its private repetitions saves more than the possible increase
on its external facts. On the remaining states 0 and 3, a paired edge costs two when equal
and one otherwise. The exact objective is
\[
2\sum_x(2\deg_H(x)+1)+2m-\MC(H)=2n+10m-\MC(H).
\]
The threshold map is $k\mapsto2n+10m-k$.
There are $21n+80m$ vertices and $36n+146m$ distinct facts, with no loops.
In the entire graph, pin vertices $p_0,p_2$ have only outgoing $b$ and
$p_1,p_3$ only incoming $b$; shared $P,Q$ keep these roles. Helpers $z_i$
have only outgoing $b$ and original $x$ only incoming $b$. Hence no $bb$
walk exists, even after gluing all copies. All deletion subgraphs therefore
have the same witnesses for $ab^*c\mid ba$ and $ac\mid abc\mid ba$.
Restricting the input alphabet to $a,b,c$ gives the final claim when
$\eps,b\in R$, since longer $b$ interiors cannot occur.
\end{proof}

\section{Transferring hardness by replacing facts with paths}\label{sec:three-transfers}

To realize the certificates in Section~\ref{sec:classification}, replace
each source fact by a nonempty labeled path, its \emph{group}, whose
internal vertices are private. Every $aRc$ witness must traverse whole groups:
only group boundaries can connect paths, and $a,c$ are not internal letters.
The $ba$ branch needs more care. For example, replace $b(p,q)$ by
$d(p,h),b(h,q)$ with private $h$ and $d\ne b$. Deleting $d(p,h)$
disconnects the group, but $b(h,q),a(q,r)$ can still witness $ba$.
Deleting the final $b(h,q)$ also removes this boundary witness.

We therefore lift each feasible source deletion by deleting one designated
fact per group: the first $a$ in an $a$ group, the last $b$ in a $b$
group, and an appropriate fact in every other group. In the other direction,
we contract a target deletion to all source groups it touches. A surviving
source witness expands through intact groups, while the designated lift
also eliminates $ba$ witnesses. These two maps give equality of optima;
they do not in general give witness equivalence after arbitrary partial
group deletions. Corollary~\ref{thm:suffix} proves that stronger property
for a special replacement.
\begin{theorem}[Safe insertion]\label{thm:insertion}
Let $u,q,v\in B^*$, with $u=\eps$ or the last letter of $u$ different from $b$.
If a fixed regular $R$ contains $uv$ and $uqbv$, then $\Res(aRc\mid ba)$ is
NP-complete on loop-free databases. A reduction from a simple graph $H$ has
exact resilience $2n+10m-\MC(H)$.
\end{theorem}
\begin{proof}
The words $uv$ and $uqbv$ represent the zero- and one-$b$ source interiors.
Use the no-$bb$ graph of Theorem~\ref{thm:star}, replacing $a,b,c$ facts
by paths labeled $au,qb,vc$, respectively, with the same endpoints.
Every target $aB^*c$ walk completes its initial $au$ path, traverses zero
or one complete $qb$ paths, and completes one $vc$ path. Two consecutive
$qb$ paths would contract to an original $bb$ walk. Thus its interior is
$uv$ or $uqbv$, both accepted by $R$.

Every new $b$ head inside an $a$ path is private because $u$ does not end
in $b$; every $b$ head inside a $c$ path is private because that path ends
in $c$. Inside a $b$ path, only the last $b$ has an original head. No $a$
starts at a private vertex. Consequently a target $ba$ consists exactly
of the last $b$ and first $a$ of two groups whose source facts form $ba$.
These walk-shape restrictions remain valid after deletions.

\paragraph{Lifting deletions.} Lift a feasible source deletion to the first
fact of each affected $a$ or $c$ group and the last fact of each $b$ group.
The size is unchanged. A surviving target $aRc$ witness traverses complete
groups and contracts to source $ac$ or $abc$; a surviving $ba$ uses
designated boundary facts of undeleted source groups. Both contradict source
feasibility.

\paragraph{Contracting deletions.} Conversely, contract any feasible
target deletion to all source groups it touches. The size cannot increase,
and a surviving source $ac$, $abc$, or $ba$ would expand along intact
groups to a target witness. These two implications prove optimum equality.

All paths are nonempty and have private internal vertices, so distinct
facts and loop-freeness are preserved. Fixed word lengths give linear size;
the threshold is $2n+10m-k$. NP membership follows from fixed-automaton
reachability. Optimum equality does not imply witness correspondence under
arbitrary partial deletions: cutting a $qb$ path before its last fact may
leave that $b$ available for $ba$. This is why the lift cuts the last $b$.
\end{proof}

\begin{theorem}[Extended serial slice]\label{thm:extended-slice}
Let $u,q\in B^*$ and $v\in B^+$, with $u=\eps$ or its last letter different
from $b$. If $R\cap u(qb)^*v=\{uqbv\}$, then $\Res(aRc\mid ba)$ is
NP-complete on loop-free databases. The reduction preserves
$4n+18m-\MC(H)$.
\end{theorem}
\begin{proof}
In the complete serial graph of Theorem~\ref{thm:abdc}, rename $d$ to a
formal symbol $\delta$, and replace $a,b,\delta,c$ by $au,qb,v,c$ paths.
Every $\delta$ head is a private $h$ with only an outgoing $c$; every
$c$ tail is such an $h$, and none receives an original $a$ or $b$.
Thus every target $aB^*c$ walk has an interior of the form $u(qb)^k v$,
including walks with cycles and repeated traversal of $b$ facts. As $qb$ is nonempty,
different $k$ give different lengths; the slice condition accepts exactly
$k=1$, yielding precisely the expansions of source $ab\delta c$.

The new $b$ heads in $a$ paths are private. Those in $\delta$ paths are
private or are $h$, which has no outgoing $a$, even if $v$ ends in $b$.
Only the last $b$ of a $b$ path can participate in $ba$.

\paragraph{The deletion maps.} Lift source
deletions at the first fact of $a,\delta$ groups, the last fact of $b$
groups, or the unchanged $c$. A surviving $aRc$ witness contracts to
$ab\delta c$, and a surviving $ba$ uses two undeleted source facts.
Conversely, contract a feasible target deletion to its touched groups;
any remaining source witness would expand to a target witness. The
respective sizes are equal and nonincreasing, proving the exact value.

No group has length zero. If $v$ is the single letter $b$, its new fact
cannot coincide with an original $b$ because no original $b$ enters $h$.
All other possible equal-label paths have private internal vertices or
retain distinct original facts. The construction is loop-free and linear,
with threshold $4n+18m-k$. Fixed-query reachability gives NP membership.
\end{proof}

For example, $R=b(db)^*$ satisfies
$R\cap b^*db=\{bdb\}$. Taking $u=q=\eps,v=db$ proves hardness for this
alternating infinite local language. Allowing the final $b$ in $v$ is essential for this application.

\begin{theorem}[Separated branches]\label{thm:branch-transfer}
Suppose $R$ contains $xb$ and $y$, where $x\in B^*$, $y\in B^+$, and the
last letter of $y$ differs from $b$. Then $\Res(aRc\mid ba)$ is NP-complete
on loop-free databases, with exact reduction value $4m-\MC(H)$.
\end{theorem}
\begin{proof}
The two accepted words realize the source interiors $b$ and $d$.
In the branching graph of Theorem~\ref{thm:branch}, replace each $b$ by a
private $xb$ path and each $d$ by a private $y$ path; keep $a,c$.
Every original $a$ head is a private $k$ or a source vertex. Its internal
continuations are respectively $b$ or $d$ facts, each reaching a private
$v$ with only $a,c$ outgoing. No $a$ head is a $c$ tail. Therefore every
target $aB^*c$ walk has interior $xb$ or $y$, both accepted.
Only the last $b$ of an $xb$ group has an original head. All other new
$b$ heads are private, including those in a $y$ group because $y$ does
not end in $b$. Thus a target $ba$ uses the last fact of a replaced source $b$
and an unchanged $a$ from a source $ba$ witness.

\paragraph{The deletion maps.} Lift source deletions to the last fact of $b$ groups, the first fact of
$d$ groups, or the unchanged $a,c$. A target witness after this lift
would contract to a source witness. Contract any feasible target deletion
to touched source groups; a remaining source witness would expand along
intact groups. Group disjointness gives the two cost inequalities.

The nonempty paths and fresh vertices preserve distinct facts and
loop-freeness. Their fixed lengths give a linear construction and
threshold $4m-k$; fixed-query reachability gives membership in NP.
\end{proof}

\subsection{Special cases and residual witness correspondence}
Taking $q=\eps$, $u\in D^*$, and $v\in D^+$ in
Theorem~\ref{thm:extended-slice} replaces $a$ by $au$ and $\delta$ by $v$,
while leaving $b,c$ unchanged. The theorem also permits $v$ to contain $b$.
The following insertion special case has a stronger property: witness
correspondence holds after every target deletion, including infeasible ones.

\begin{corollary}[Common suffix, with residual equivalence]\label{thm:suffix}
If $w,bw\in R$, then $\Res(aRc\mid ba)$ is NP-complete on loop-free
databases, with exact reduction value $2n+10m-\MC(H)$.
When only $c$ facts of the no-$bb$ seed are replaced by $wc$ paths,
the target query under \emph{every} deletion set $Z$ is true if and only
if the source query is true after removing all source facts whose groups
are touched by $Z$. The condition on $w$ is decidable in
$O(n_A^2|B|)$ time from an $n_A$-state DFA.
\end{corollary}
\begin{proof}
The hardness and cost are Theorem~\ref{thm:insertion} with
$u=q=\eps,v=w$ (here $q$ denotes the replacement word).
For the stronger residual claim, every target $aRc$ witness traverses a
complete $wc$ group after zero or one original $b$ facts, so contracts to
an intact source $ac$ or $abc$. Every target $ba$ uses unchanged singleton
groups. Conversely every surviving source $ac,abc,ba$ expands along intact
groups to a target witness. These implications hold for arbitrary $Z$,
including infeasible ones; they use the fact that no $a$ or $b$ group was
expanded. They do not establish residual equivalence for general insertion.
For a DFA $(Q,B,\delta,q_0,F_A)$, a witness $w$ exists exactly when the
synchronous product reaches $F_A\times F_A$ from
$(q_0,\delta(q_0,b))$. A product search gives the bound and a witness.
\end{proof}

For instance $w=d$ gives the hard query $adc\mid abdc\mid ba$.
The seed contains $11n+44m$ $c$ facts: each of its $n+4m$ unary
repetitions has one main $c$ and two in each of five pins. Expanding them
gives $32n+124m$ vertices and $47n+190m$ facts. More generally, any fixed
regular $S$ containing $bd$ makes $a(\{d\}\cup S)c\mid ba$ hard by the
same corollary. For the particular query $adc\mid abdc\mid ba$, the exact
state objective uses the serial bits and costs,
except that $D(x,y)=\one{(s_x\lor r_x)\land\neg p_y}$; here $p$
records reachability after $a(\eps\mid b)d$. The additional $s_x$
term accounts for the direct $ad$ branch of this particular query.

\section{Consequences of the classification}\label{sec:scope}
\begin{corollary}[One interior word]\label{thm:word}
For $w\in B^*$, resilience of $awc\mid ba$ is polynomial-time computable
when $w$ has no repeated letter and either contains no $b$ or ends in $b$.
In every other case its decision problem is NP-complete.
\end{corollary}
\begin{proof}
The singleton $\{w\}$ is local exactly when $w$ has no repeated letter.
For a repetition, the segment between two occurrences of the same letter
can be traversed again in any accepting local presentation, producing a
different accepted word. Without repetitions, the first letter, last letter
and consecutive pairs force exactly the unique word; $w=\eps$ has the
presentation with no allowed nonempty word. Theorem~\ref{thm:regular-classification}
gives the two stated containments. The repeated-letter hardness also
follows directly from the published finite infix-free theorem
\cite[Theorem 6.1]{rpq}.
\end{proof}

\begin{corollary}[Depth-one interiors]\label{cor:depth}
For $R\subseteq\{\eps\}\cup B$, resilience of $aRc\mid ba$ is in PTIME
when $b\notin R$ or $R=\{b\}$, and is NP-complete otherwise.
\end{corollary}
\begin{proof}
Every such $R$ is local: take $I=F=R\cap B$, no allowed pair, and its
own empty-word bit. The two containments in
Theorem~\ref{thm:local-classification} become exactly the stated conditions.
\end{proof}

\section{Related work}\label{sec:related}
\paragraph{Source deletion and shared costs.}
A flow network minimizes source deletions for projected chain joins on
distinct relations~\cite[Theorem 2.6]{BunemanKT02}. Aggregated deletion
propagation extends resilience to a target number of answers~\cite{hu2020adp};
generalized deletion propagation also admits an ILP formulation~\cite{gdp2025}.
Our cut accounts for shared facts via the state objective in
Section~\ref{sec:algorithms}. Its $r_v\le t_v$ constraint uses the final
$b$ of $Kb$; a $b$-free interior in $\{d,db\}$ can reach $c$ without an
incoming $b$, so this state encoding does not extend directly to the mixture.

\paragraph{Local languages and hardness criteria.}
Amarilli et al.~\cite{rpq} prove tractability for local languages
(Theorem 3.15) and one-dangling languages (Proposition 7.10), whose
fresh-letter condition covers our $b$-free case. Our cut for interiors ending in $b$
extends that case. Their extended version lists $ab^*c\mid ba$ as unclassified;
Theorem~\ref{thm:star} proves set NP-completeness.
Their letter-Cartesian characterization and four-legged theorem
\cite[Proposition 3.7 and Theorem 5.3]{rpq} yield our nonlocal branch.
For local $R$, $aRc\mid ba$ is infix-free but not four-legged:
$ba$ has no internal position, and splicing words in $aRc$ preserves locality.

The gadget criterion of~\cite[Proposition 4.11]{rpq} requires distinguished
elements without incoming facts and an odd-path condensation. Our branching
boundaries have incoming $a$ facts, and copies can create additional $adc$
witnesses; conditional minimization handles these walks.

\paragraph{Conjunctive queries and composition.}
CQ resilience has also been studied through parameterized complexity~\cite{miao2020parameterized}.
The self-join-free classification~\cite{freire} extends to binary CQs with
one repeated relation symbol occurring at most twice~\cite{freire2020selfjoins}.
This class does not encompass our RPQ unions or infinite interiors.
The earlier Independent Join Path proposal was conjectural
\cite[Conjecture 49]{freire2020selfjoins}. Makhija and Gatterbauer
\cite[Definition 7.3 and Theorem 7.4]{ilp} prove sufficiency for a modified
semantic criterion requiring every composition to create no additional
witnesses. Our state argument accounts for witnesses crossing between copies.
Their ILP formulation~\cite[Theorem 4.2]{ilp} gives an exact CQ objective,
without by itself ensuring polynomial-time optimization.

\paragraph{Valued constraint satisfaction and bag semantics.}
Valued constraint satisfaction problems minimize sums of cost functions~\cite{tz}.
Bodirsky, Semani\v{s}inov\'a, and Lutz~\cite[Theorem 8.15]{vcsp}
give a decidable bag-resilience dichotomy for all two-way RPQs, including
infinite languages and binary multiplicities (Remarks 7.16, 7.20, and 8.23).
Set objectives cannot repeat terms to increase their weights; our reductions
realize repeated costs using distinct facts. Our classification makes the
set/bag boundary explicit for $aRc\mid ba$.
Bodirsky and Semani\v{s}inov\'a~\cite[Theorem 1]{digraph} classify bag
resilience for finite unions of CQs over one binary relation; our queries
use several relation labels and may define infinite languages.
\section{Computational checks and research assistance}\label{sec:methods}
In Lean~4.35 we formalized Theorem~\ref{thm:regular-classification} for
encoded physical-fact set deletion: NP membership, the PTIME and NP-complete
cases, and explicit-DFA classification. We also formalized the exact value
identities in Theorems~\ref{thm:abdc}, \ref{thm:branch}, \ref{thm:star},
\ref{thm:insertion}, \ref{thm:extended-slice}, and~\ref{thm:branch-transfer}
under their formal hypotheses. The artifact documents the proofs, axioms,
and reproduction, and includes enumeration and MILP checks.

OpenAI ChatGPT assisted with translation and English-language editing.
OpenAI Codex assisted with checking the mathematical arguments for the
classification, including the reductions and minimum-cut construction;
implementing and running computational checks and Lean formalizations; and
organizing the LaTeX source files and figures.

\end{document}